\pdfoutput=1
\documentclass[journal]{IEEEtran}

\usepackage{amsmath,amssymb,amsthm,amsfonts}
\usepackage{graphicx}
\usepackage{booktabs}
\usepackage{multirow}
\usepackage{hyperref}
\usepackage{orcidlink}
\usepackage{cite}
\usepackage{microtype}
\usepackage{algorithm}
\usepackage{algorithmic}

\hypersetup{colorlinks=true,linkcolor=blue!60!black,citecolor=blue!60!black,urlcolor=blue!60!black}

\newtheorem{theorem}{Theorem}

\newtheorem{definition}{Definition}

\newcommand{\sys}{\textsc{FedQuota}}
\newcommand{\eps}{\varepsilon}

\begin{document}

\title{\sys{}: Budgeted Private Selective Voting for Heterogeneous Federated Distillation}

\author{Daniel~Commey\,\orcidlink{0000-0001-5759-918X}}

\maketitle

\begin{abstract}
Client-level differential privacy is hard to enforce in federated learning when clients run incompatible model architectures on skewed local data. Parameter averaging and shared-space prototype aggregation cannot combine representations across mismatched backbones, while dense private voting over $M$ unlabeled proxy samples incurs $\ell_2$ sensitivity proportional to $\sqrt{M}$ and lets specialists cast uninformative votes on unseen classes. We propose \sys{}, a single-round protocol for client-level $(\eps,\delta)$-differentially private federated distillation across arbitrary local architectures without labeled public data. Each client independently trains a local teacher, scores a fixed unlabeled public proxy pool using local feature proximity and prediction stability under augmentation, and casts at most $s \ll M$ hard one-hot votes subject to a per-class cap that enables budgeted abstention. Fixed-length secure aggregation sums the masked $M \times C$ binary vote matrices with distributed Skellam noise, hiding which proxy indices each client selected and bounding replace-one-client sensitivity at $\Delta_1 \le 2s$ and $\Delta_2 \le \sqrt{2s}$. The server distills the noisy aggregate histogram into a single student using bounded signal-to-noise weighting. Across CIFAR-10, CIFAR-100, EMNIST-Balanced, and Speech Commands v0.02 (1{,}000 natural speakers), \sys{} uses one public hyperparameter rule with no private tuning, and all budgets use $\delta = 10^{-6}$. On CIFAR-10 with four incompatible backbones and an unlabeled Tiny-ImageNet proxy ($N=1{,}000$, $\alpha=0.1$), \sys{} reaches 55.8\% accuracy at $\eps=1.0$, outperforming a parallel-composed four-cohort differentially private prototype ensemble by 22.78 percentage points and capped confidence-only voting by 5.56 percentage points across 10/10 partitions, while uploading 21.9\,KiB per client under SecAgg+. On Speech Commands v0.02 with four self-supervised audio encoders and a disjoint-word proxy, \sys{} reaches 65.6\% at $\eps=4.0$ ($+40.95$ percentage points over the prototype ensemble), while capped confidence-only voting leads by 2.01 percentage points. White-box transcript membership inference stays below the Kairouz--Oh--Viswanath bound, and loss-based attacks on the distilled student remain near chance (0.517--0.565 AUC).
\end{abstract}


\section{Introduction}
\IEEEPARstart{C}{ross-device} and cross-silo federated learning (FL) deployments rarely share a single model architecture. Edge devices differ in memory, latency, and accelerator support, while institutions maintain distinct legacy encoders and proprietary pipelines. Standard aggregation methods such as FedAvg~\cite{mcmahan2017communication} and user-level DP-FedAvg~\cite{mcmahan2018learning} average parameter vectors of identical shape and dimension. When clients train incompatible architectures---for example, mixing Vision Transformers and convolutional networks, or distinct self-supervised speech encoders---weight averaging fails, and restricting aggregation to a single homogeneous cohort discards the remaining participants.

Knowledge distillation over an unlabeled public proxy dataset $\mathcal{P}$ bypasses parameter compatibility by exchanging predictions rather than weights~\cite{li2019fedmd,lin2020ensemble}. Client-level differential privacy (DP) against an honest-but-curious server causes two problems in federated distillation. First, if every client votes on all $M$ proxy samples, the replace-one-client $\ell_2$ sensitivity scales as $\sqrt{2M}$, forcing distributed noise variance to grow linearly with $M$~\cite{zhu2020aedpfl}. Second, under strong label skew and out-of-distribution (OOD) proxy pools, a client trained on one or two classes votes inaccurately on the remaining proxies, diluting the ensemble margin while paying the full privacy penalty. Sending auxiliary confidence scores, routing weights, or chosen proxy indices in the clear violates the DP guarantee unless those signals are jointly privatized; applying server-side noise after inspecting the exact sum fails against an honest-but-curious server.

\sys{} uses \emph{budgeted, class-capped selective voting} inside fixed-length secure aggregation with distributed Skellam noise~\cite{agarwal2021skellam}. Each client keeps its encoder and local teacher private and scores the $M$ unlabeled proxies on-device by local feature proximity and prediction stability under augmentation, and selects at most $s \ll M$ proxies subject to a per-class cap $k_{\max}$. Whenever a skewed client cannot fill all $s$ slots without exceeding $k_{\max}$ on its few known classes, it abstains on the remaining slots by leaving rows zero. Because every client submits a full, fixed-length $M \times C$ binary matrix into secure aggregation~\cite{bonawitz2017practical,bell2020secure}, the server observes only the aggregate noisy integer histogram $H_{\mathrm{noisy}}$ and does not observe which $s$ indices any client selected.

We evaluate \sys{} on four datasets in two modalities (vision and speech) with proxies that range from near-in-distribution to zero overlap. The contributions are:
\begin{enumerate}
\item \textbf{One-shot client-level DP without index leakage.} Enforcing $\sum_{m,c} V_i[m,c] \le s$ yields $\Delta_1 \le 2s$ and $\Delta_2 \le \sqrt{2s}$ under replace-one-client adjacency, cutting Skellam noise variance by roughly $M/s$ relative to dense voting while hiding selection indices inside fixed-length secure aggregation and tolerating up to a $\gamma$ fraction of colluding or dropped clients.
\item \textbf{Class-capped abstention and OOD concentration.} Combining local feature proximity, augmentation stability, and a per-class cap curbs dominant-class flooding under skewed Dirichlet partitions and concentrates votes on in-distribution proxies without spending extra privacy budget.
\item \textbf{Proxy-overlap comparison across modalities.} On CIFAR-10 with a Tiny-ImageNet proxy, proximity improves accuracy over capped confidence-only voting at $\eps \le 1$. With an STL-10 proxy, the two methods stay within a fraction of a point, and both beat uncapped confidence, dense voting, and prototype ensembles. On disjoint-word Speech Commands proxies, capped confidence-only voting leads \sys{} for $\eps \ge 2$, while both beat four-cohort prototype ensembles by wide margins.
\item \textbf{Public hyperparameter rule and empirical audit.} A single fixed public rule for $(s, k_{\max})$ avoids unbudgeted private tuning~\cite{papernot2022hyperparameter}. White-box Neyman--Pearson Skellam log-likelihood-ratio audits on $H_{\mathrm{noisy}}$ stay below the Kairouz--Oh--Viswanath (KOV) bound, and shadow loss attacks on the distilled student remain near chance.
\end{enumerate}

\section{Related Work}
\begin{table}[!t]
\centering
\caption{Qualitative comparison with representative private and distillation-based FL protocols.}
\label{tab:related}
\resizebox{\linewidth}{!}{%
\begin{tabular}{@{}lcccccc@{}}
\toprule
Method & Model & Adjacency & Untrusted & No Labeled & Index & One- \\
       & Hetero. &          & Server DP & Public Data & Hiding & Shot \\
\midrule
DP-FedAvg~\cite{mcmahan2018learning} & No & Client & No (central) & Yes & N/A & No \\
FedDF~\cite{lin2020ensemble} & Yes & None & No & Yes & No & No \\
PATE~\cite{papernot2018scalable} & Yes & Teacher/Rec. & No & Yes & No & No \\
AE-DPFL~\cite{zhu2020aedpfl} & Yes & Client (add/rem.) & Yes (MPC) & Yes & N/A & Yes \\
FedAUXfdp~\cite{hoech2022fedauxfdp} & Shared & Record & Yes (client) & Yes & No & Yes \\
PrivateKT~\cite{qi2023privatekt} & Yes & Record (LDP) & Yes (LDP) & Yes & No & No \\
DP-Proto Ens. & Cohort & Client & Yes (SecAgg) & Yes & N/A & Yes \\
\textbf{\sys{}} & \textbf{Yes} & \textbf{Client} & \textbf{Yes (Skellam)} & \textbf{Yes} & \textbf{Yes} & \textbf{Yes} \\
\bottomrule
\end{tabular}}
\end{table}

Among the protocols in Table~\ref{tab:related}, only \sys{} hides which proxy indices each client selected.

\textbf{User-level DP federated learning.}
DP-FedAvg~\cite{mcmahan2018learning} clips per-client parameter updates and injects Gaussian noise across communication rounds. Because floating-point Gaussian noise interacts poorly with modular integer arithmetic in secure aggregation~\cite{bonawitz2017practical,bell2020secure}, the distributed Skellam mechanism~\cite{agarwal2021skellam} sums independent integer Skellam shares across clients and derives exact integer-order R\'enyi DP (RDP)~\cite{mironov2017renyi} bounds without exposing exact aggregates to the server. Both families require identical parameter shapes across all clients.

\textbf{Private federated distillation and voting.}
FedMD~\cite{li2019fedmd} and FedDF~\cite{lin2020ensemble} fuse heterogeneous local models through unlabeled public proxy predictions without client-level DP. PATE~\cite{papernot2018scalable} aggregates votes from disjoint teachers via noisy argmax, assuming a trusted aggregator and many teachers per query. AE-DPFL~\cite{zhu2020aedpfl} introduces agent-level add/remove DP voting via MPC-Vote and distributed Gaussian noise; our DenseVote baseline adapts that dense voting rule to Skellam noise under replace-one-client adjacency. FedAUX~\cite{sattler2021fedaux} and FedAUXfdp~\cite{hoech2022fedauxfdp} apply certainty-weighted one-shot distillation using continuous soft outputs over a shared frozen feature extractor under record-level DP. PrivateKT~\cite{qi2023privatekt} performs multi-round active knowledge transfer using local DP perturbations on individual predictions. \sys{} instead protects each client under replace-one-client adjacency against an honest-but-curious server, in one round. A hard vote quota $s$ and a per-class cap bound each client's contribution, and fixed-length Skellam secure aggregation does not reveal which proxy indices a client chose.

\textbf{Prototype aggregation.}
FedProto~\cite{tan2022fedproto} communicates class-mean feature prototypes instead of gradients. When every client shares an identical frozen encoder, client-level DP prototype aggregation clips each client's stacked $C \times d$ class-mean matrix to bounded $\ell_2$ norm and adds Gaussian noise. Across $K$ disjoint incompatible encoder cohorts with fixed, data-independent cohort membership, parallel composition~\cite[Theorem~4]{mcsherry2009privacy} lets each cohort aggregate its own DP prototype classifier at full $(\eps,\delta)$ and ensemble predictions on $\mathcal{P}$. Our evaluation benchmarks \sys{} directly against this four-cohort baseline.

\section{Threat Model and System Design}

\begin{figure*}[!t]
\centering
\includegraphics[width=\textwidth]{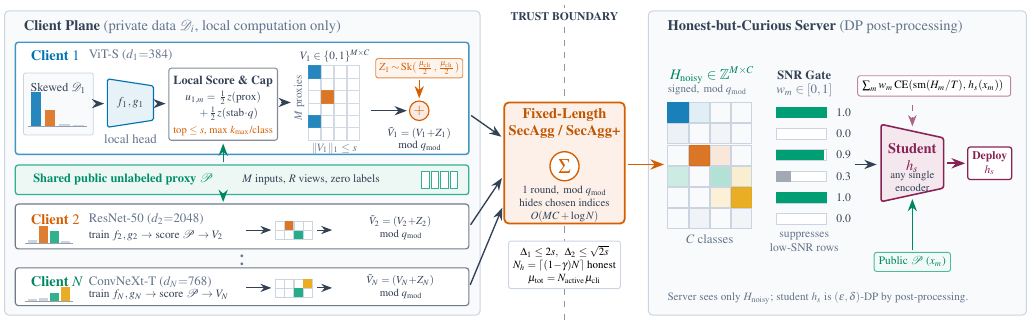}
\caption{Architecture of \sys{}. Clients run incompatible encoders (e.g., ViT-S, ResNet-50, ConvNeXt-T) on skewed private data $\mathcal{D}_i$, score the shared public unlabeled proxy pool $\mathcal{P}$, and form a sparse binary vote matrix $V_i$ ($\|V_i\|_1 \le s$, capped at $k_{\max}$ per class). Adding independent two-parameter Skellam noise $Z_i \sim \mathrm{Skellam}(\mu_{\mathrm{cli}}/2, \mu_{\mathrm{cli}}/2)$ modulo $q_{\mathrm{mod}}$ inside fixed-length SecAgg/SecAgg+ hides the chosen indices across the trust boundary. The server observes only the signed, centered aggregate $H_{\mathrm{noisy}}$ (whose entries may be negative), attenuates low-SNR rows via bounded gates $w_m \in [0, 1]$, and distills soft targets $\mathrm{sm}(H_m/T)$ (softmax on row $H_m = H_{\mathrm{noisy}}[m,:]$) into a single student $h_s$ using weighted cross-entropy ($\mathrm{CE}$).}
\label{fig:overview}
\end{figure*}

\subsection{Threat Model and Privacy Definition}
We consider a fixed public roster of $N$ clients and an honest-but-curious server. Each client $i \in [N]$ holds a private dataset $\mathcal{D}_i$ over $C$ classes and a local feature encoder $f_i$ whose architecture and output dimension $d_i$ may differ across clients. A fixed unlabeled public proxy pool $\mathcal{P} = \{x_1, \dots, x_M\}$ is public to all parties; no labeled public training data are used. We model two corruption/availability events leaving at least $N_h = \lceil (1-\gamma)N \rceil$ honest, active clients: (a) \emph{collusion}, where up to $\lfloor \gamma N \rfloor$ clients participate ($N_{\mathrm{active}} = N$) and share their own inputs and noise with the server, and (b) \emph{dropout}, where up to $\lfloor \gamma N \rfloor$ clients abort before aggregation ($N_{\mathrm{active}} = N_h$). Setting $\mu_{\mathrm{cli}} = \mu / N_h$ guarantees honest aggregate variance at least $\mu$ in both cases; under full participation with collusion, total observed variance is $\mu_{\mathrm{tot}} = N_{\mathrm{active}} \mu_{\mathrm{cli}} = (N / N_h)\mu \approx \mu/(1-\gamma)$, whereas under pure dropout with $\gamma N$ offline, $\mu_{\mathrm{tot}} = \mu$. We adopt \emph{replace-one-client adjacency} restricted to honest clients with fixed participation: two federated datasets $\mathcal{D}$ and $\mathcal{D}'$ are neighboring ($\mathcal{D} \sim \mathcal{D}'$) if they differ arbitrarily in the local dataset $\mathcal{D}_i$ of at most one honest client $i$.

\begin{definition}[Client-Level $(\eps,\delta)$-DP and RDP~\cite{mironov2017renyi}]
A randomized mechanism $\mathcal{M}$ satisfies $(\eps,\delta)$-DP if for all $\mathcal{D} \sim \mathcal{D}'$ and measurable sets $S$, $\Pr[\mathcal{M}(\mathcal{D}) \in S] \le e^{\eps}\Pr[\mathcal{M}(\mathcal{D}') \in S] + \delta$. It satisfies $(\alpha,\rho)$-RDP of order $\alpha > 1$ if the R\'enyi divergence $D_\alpha(\mathcal{M}(\mathcal{D}) \,\|\, \mathcal{M}(\mathcal{D}')) \le \rho$ for all $\mathcal{D} \sim \mathcal{D}'$.
\end{definition}

\subsection{Protocol Description}
The protocol runs in one round and has five steps (Fig.~\ref{fig:overview}, Algorithm~\ref{alg:fedquota}).

\begin{algorithm}[!t]
\caption{\sys{} Single-Round Protocol}
\label{alg:fedquota}
\begin{algorithmic}[1]
\REQUIRE Public unlabeled proxy pool $\mathcal{P} = \{x_m\}_{m=1}^M$, budget $s \le M$, per-class cap $k_{\max}$, privacy parameters $(\eps, \delta)$, honest count $N_h = \lceil (1-\gamma)N \rceil$, integer modulus $q_{\mathrm{mod}}$, views $R$.
\STATE Server calibrates honest Skellam variance $\mu$ via Theorem~\ref{thm:privacy} and broadcasts $(s, k_{\max}, \mu_{\mathrm{cli}} = \mu / N_h, q_{\mathrm{mod}})$.
\FOR{each client $i \in [N]$ in parallel (local)}
  \STATE Train local teacher $g_i$ on $\mathcal{D}_i$ using local encoder $f_i$.
  \FOR{$m = 1, \dots, M$}
    \STATE Compute $\bar{p}_{i,m}$, $\hat{y}_{i,m}$, $q_{i,m}$, $\mathrm{stab}_{i,m}$ (Eq.~\ref{eq:stab}), and $\mathrm{prox}_{i,m}$.
  \ENDFOR
  \STATE Form z-scored utility $u_{i,m} = 0.5\, z(\mathrm{prox}_{i,m}) + 0.5\, z(\mathrm{stab}_{i,m} \cdot q_{i,m})$.
  \STATE Initialize $V_i \leftarrow \mathbf{0}^{M \times C}$, class counts $\mathrm{count}[\cdot] \leftarrow 0$, total $t \leftarrow 0$.
  \FOR{$m$ in $\mathrm{argsort}(-u_i)$}
    \IF{$t = s$} \STATE \textbf{break} \ENDIF
    \IF{$\mathrm{count}[\hat{y}_{i,m}] < k_{\max}$}
      \STATE $V_i[m, \hat{y}_{i,m}] \leftarrow 1$; $\mathrm{count}[\hat{y}_{i,m}] \mathrel{+}= 1$; $t \mathrel{+}= 1$.
    \ENDIF
  \ENDFOR
  \STATE Sample $Z_i \sim \mathrm{Skellam}(\mu_{\mathrm{cli}}/2, \mu_{\mathrm{cli}}/2)^{M \times C}$.
  \STATE Submit $\tilde{V}_i = (V_i + Z_i) \bmod q_{\mathrm{mod}}$ to SecAgg.
\ENDFOR
\STATE Server receives $H_{\mathrm{noisy}} = \sum_{i=1}^N (V_i + Z_i)$ (centered mod $q_{\mathrm{mod}}$).
\STATE Compute bounded weights $w_m$ (Eq.~\ref{eq:weights}) and temperature $T$.
\STATE Train student $h_s$ on $\mathcal{P}$ minimizing weighted cross-entropy to $\mathrm{Softmax}(H_{\mathrm{noisy}}[m,:]/T)$.
\RETURN Student $h_s$.
\end{algorithmic}
\end{algorithm}

\textbf{1) Independent local training.} Each client $i$ trains a local classifier head $g_i$ (linear or nonlinear MLP) on its own private data $\mathcal{D}_i$ using its local backbone $f_i$. No parameters, gradients, or embeddings leave the device.

\textbf{2) Local proxy scoring.} Given $R$ views $\{x_m^{(r)}\}_{r=1}^R$ of each proxy $x_m \in \mathcal{P}$ (clean eval crop, horizontal flip, and mild augmentations for vision; additive noise and small temporal shift for audio), client $i$ computes the mean predicted probability $\bar{p}_{i,m} = \frac{1}{R}\sum_{r=1}^R \mathrm{Softmax}(g_i(f_i(x_m^{(r)})))$, predicted label $\hat{y}_{i,m} = \arg\max_c \bar{p}_{i,m}[c]$, and confidence $q_{i,m} = \bar{p}_{i,m}[\hat{y}_{i,m}]$. It computes augmentation stability as
\begin{equation}
\label{eq:stab}
\begin{split}
\mathrm{stab}_{i,m} &= \frac{1}{2R}\sum_{r=1}^R \mathbb{I}\!\left[\hat{y}_{i,m}^{(r)} = \hat{y}_{i,m}\right] \\
&\quad + \frac{1}{2}\!\left(1 - \frac{1}{2R}\sum_{r=1}^R \left\|p_{i,m}^{(r)} - \bar{p}_{i,m}\right\|_1\right),
\end{split}
\end{equation}
and local feature proximity $\mathrm{prox}_{i,m}$ as the mean cosine similarity between $\ell_2$-normalized $f_i(x_m^{(1)})$ and its top-3 nearest neighbors in $f_i(\mathcal{D}_i)$. Both signals are z-scored independently across $m \in [M]$ on client $i$ so that neither scale dominates across architectures, giving $u_{i,m} = 0.5\, z(\mathrm{prox}_{i,m}) + 0.5\, z(\mathrm{stab}_{i,m} \cdot q_{i,m})$.

\textbf{3) Class-capped budgeted selection and abstention.} Sorting proxies in descending order of $u_{i,m}$, client $i$ greedily selects proxy $m$ if total selected votes are below $s$ and the count already assigned to predicted class $\hat{y}_{i,m}$ is below $k_{\max}$. Selected rows receive a single $1$ at column $\hat{y}_{i,m}$; all other entries are $0$. If a highly skewed client owns only one or two classes and runs out of eligible cap slots, it abstains on the remaining budget by leaving rows zero. Because $\sum_{m,c} V_i[m,c] \le s$ holds regardless of abstention, the sensitivity bound never widens.

\textbf{4) Fixed-length secure aggregation and modulus sizing.} Each client draws $Z_i \sim \mathrm{Skellam}(\mu_{\mathrm{cli}}/2, \mu_{\mathrm{cli}}/2)^{M \times C}$ via the difference of two independent Poisson draws and submits $\tilde{V}_i = (V_i + Z_i) \bmod q_{\mathrm{mod}}$ to a single-round secure aggregation protocol~\cite{bonawitz2017practical,bell2020secure}. Every client sends a full $M \times C$ vector, so the server receives only the sum and not which $s$ indices were chosen. Modular reduction preserves DP by post-processing; wrap-around affects only utility. We use signed 16-bit arithmetic ($q_{\mathrm{mod}} = 2^{16}$, centered range $[-32{,}768, 32{,}767]$). In the noisiest evaluated configuration (DenseVote, $M=2{,}048$, $\eps=0.5$, $N=2{,}000$, $\sigma \approx 679$), the maximum signal plus noise stays more than $45\sigma$ below $32{,}767$. For \sys{} at $s=128$ and $\eps=0.5$ ($\sigma \approx 170$), the margin exceeds $180\sigma$. Wrap-around across all $MC$ entries is therefore negligible, and larger deployments use 24- or 32-bit moduli.

\textbf{5) Bounded-weight student distillation.} As pure post-processing on $H_{\mathrm{noisy}}$, the server extracts for each row $m$ the top-1 count $v_m^{(1)}$, top-2 count $v_m^{(2)}$, margin $g_m = v_m^{(1)} - v_m^{(2)}$, and median positive row sum $\tilde{r}$. Letting $\sigma = \sqrt{\mu_{\mathrm{tot}}}$, each proxy receives a bounded weight in $[0, 1]$:
\begin{equation}
\label{eq:weights}
w_m = \mathrm{clip}\!\left(\frac{v_m^{(1)}/\sigma - 0.5}{2.5},\, 0,\, 1\right) \cdot \mathrm{clip}\!\left(\frac{g_m/(\sqrt{2}\sigma)}{1.5},\, 0.25,\, 1\right),
\end{equation}
with temperature $T = \max(\sigma,\, 0.15\,\tilde{r},\, 10^{-3})$. Capping $w_m$ prevents weight collapse at loose privacy ($\eps \ge 4$): unbounded polynomial weights such as $(v_m^{(1)}/\sigma)^4$ concentrate nearly all distillation mass on a handful of proxies as $\sigma \to 0$, causing non-monotonic accuracy drops. Bounding $w_m \in [0, 1]$ and flooring $T$ at $0.15\,\tilde{r}$ avoids this collapse and matches the non-private oracle smoothly as $\sigma \to 0$ (where weights default to $\mathrm{clip}(r_m/\tilde{r}, 0.25, 1)$ for $r_m > 0$ and $0$ otherwise).

\section{Privacy, Utility, and Communication Analysis}

\begin{theorem}[Client-Level Transcript Privacy]
\label{thm:privacy}
Suppose each honest client submits $V_i \in \{0,1\}^{M \times C}$ with $\sum_{m,c} V_i[m,c] \le s$, at least $N_h = \lceil (1-\gamma)N \rceil$ honest, active clients add independent $\mathrm{Skellam}(\mu/(2N_h), \mu/(2N_h))$ noise per coordinate, and secure aggregation reveals only $H_{\mathrm{noisy}} \pmod{q_{\mathrm{mod}}}$. Under replace-one-client adjacency on honest clients with fixed participation, releasing $H_{\mathrm{noisy}} \pmod{q_{\mathrm{mod}}}$ satisfies $(\alpha, \rho_\alpha)$-RDP for every integer $\alpha \ge 2$ with
\begin{equation}
\rho_\alpha \le \frac{\alpha s}{\mu} + \min\!\left(\frac{(2\alpha + 5)s}{2\mu^2},\; \frac{3s}{\mu}\right),
\end{equation}
and satisfies $(\eps,\delta)$-DP for $\eps = \min_{\alpha \ge 2}\!\left[\rho_\alpha + \frac{\log(1/\delta)}{\alpha - 1}\right]$.
\end{theorem}

\begin{proof}
For any two valid matrices $V_i, V_i' \in \{0,1\}^{M \times C}$ each containing at most $s$ ones, the difference $V_i - V_i' \in \{-1, 0, 1\}^{M \times C}$ has at most $2s$ nonzero entries (attained when supports are disjoint and both equal $s$). Hence $\Delta_1 = \|V_i - V_i'\|_1 \le 2s$ and $\Delta_2 = \|V_i - V_i'\|_2 \le \sqrt{2s}$. By infinite divisibility of the Skellam distribution, the sum of the $N_h$ honest noise shares follows $\mathrm{Skellam}(\mu/2, \mu/2)^{M \times C}$ independently of colluding clients' inputs and shares. Substituting $\Delta_1 \le 2s$ and $\Delta_2^2 \le 2s$ into Corollary~3.6 of~\cite{agarwal2021skellam} gives
\[
\rho_\alpha \le \frac{\alpha (2s)}{2\mu} + \min\!\left(\frac{(2\alpha - 1)(2s) + 6(2s)}{4\mu^2},\; \frac{3(2s)}{2\mu}\right),
\]
which simplifies to the stated bound. By DP post-processing, modular reduction $\bmod\, q_{\mathrm{mod}}$, any additive noise from colluding clients, the weights in~\eqref{eq:weights}, and downstream student distillation preserve $(\eps,\delta)$-DP. Optimizing over integer $\alpha \in \{2, \dots, 512\}$ yields $(\eps,\delta)$-DP~\cite{mironov2017renyi}.
\end{proof}

\begin{theorem}[Pairwise Margin SNR Condition]
\label{thm:snr}
Fix a proxy $x_m$ with true class $y_m$ and a fixed clean runner-up class $c^* \ne y_m$, and let $g_s(x_m) = H_s[m, y_m] - H_s[m, c^*] > 0$ denote the clean aggregate vote margin under budget $s$ and $g_M(x_m) > 0$ under dense voting ($s=M$). Let $\mu_s$ and $\mu_M$ be the Skellam variances calibrated to the same $(\eps,\delta)$ via Theorem~\ref{thm:privacy}. Before modular reduction, selective voting yields strictly higher pairwise margin signal-to-noise ratio against $c^*$ than dense voting if and only if
\begin{equation}
\label{eq:snr_cond}
\frac{g_s(x_m)}{g_M(x_m)} > \sqrt{\frac{\mu_s}{\mu_M}}.
\end{equation}
\end{theorem}

\begin{proof}
Because $H_{\mathrm{noisy}}[m, y_m]$ and $H_{\mathrm{noisy}}[m, c]$ receive independent $\mathrm{Skellam}(\mu/2, \mu/2)$ noise of variance $\mu$, their difference has mean $g(x_m)$ and variance $2\mu$. Thus $\mathrm{SNR}_s(x_m) = g_s(x_m)/\sqrt{2\mu_s} > g_M(x_m)/\sqrt{2\mu_M} = \mathrm{SNR}_M(x_m)$ holds if and only if~\eqref{eq:snr_cond} holds.
\end{proof}

At $M=256$, $s=16$, $\eps=4.0$, and $\delta=10^{-6}$, Theorem~\ref{thm:privacy} calibrates $\mu_{16} \approx 64.45$ versus $\mu_{256} \approx 1{,}011.99$, so retaining $\sqrt{64.45/1011.99} \approx 25.24\%$ of the clean vote margin suffices for higher pairwise SNR. Theorem~\ref{thm:snr} describes a single fixed-pair signal-to-noise comparison rather than full multiclass accuracy; empirically, concentration dominates at tight privacy ($\eps \le 2$), whereas broader proxy coverage across $\mathcal{P}$ matters more once $\mu_s$ shrinks ($\eps \ge 4$).

\textbf{Communication complexity.}
Using $b$-bit signed integers ($b=16$), each client uploads $\lceil M C b / 8 \rceil$ payload bytes plus cryptographic setup (two 32-byte Diffie--Hellman public keys and two 32-byte Shamir shares per neighbor). Dense Bonawitz SecAgg~\cite{bonawitz2017practical} uses $N$ neighbors, giving $O(MC + N)$ uplink; SecAgg+~\cite{bell2020secure} uses a $k$-regular graph of degree $k = 3\lceil \log_2 N \rceil$, giving $O(MC + \log N)$ uplink independent of local model parameter count.

\section{Experimental Evaluation}

\subsection{Setup and Locked Public Protocol}
All privacy budgets enforce replace-one-client adjacency, $\delta = 10^{-6}$, and the same integer-order RDP-to-DP conversion across Skellam and Gaussian baselines. To avoid unbudgeted private tuning~\cite{papernot2022hyperparameter}, we fix a single public rule: for $\eps \le 1.0$, $s = \max(16, \lfloor M/16 \rfloor)$ and $k_{\max} = \lfloor s/2 \rfloor$ (\texttt{cap50}); for $\eps > 1.0$, $s = 128$ and $k_{\max} = \lfloor s/4 \rfloor$ (\texttt{cap25}). Every client baseline receives the same proxy data, $(s, k_{\max})$ where applicable, and bounded post-processing weights~\eqref{eq:weights}.

\textbf{Datasets, proxies, and heterogeneous backbones.}
Table~\ref{tab:datasets} lists all five benchmark configurations across vision and audio. All feature vectors are extracted once from frozen pretrained encoders and $\ell_2$-normalized; local teachers are trained independently in parallel via AdamW. Non-IID vision partitions follow $\mathrm{Dirichlet}(\alpha)$ with $\alpha=0.1$ (and $\alpha=0.5$ in scaling); Speech Commands v0.02 is partitioned by speaker (1{,}000 speakers with $\ge 5$ core utterances). All runs execute on a single NVIDIA RTX PRO 5000 Blackwell GPU.

\begin{table}[!t]
\centering
\caption{Benchmark configurations spanning vision and speech.}
\label{tab:datasets}
\resizebox{\linewidth}{!}{%
\begin{tabular}{@{}lcccc@{}}
\toprule
Task ($C$) & Partition & Unlabeled Proxy & Proxy Overlap & Client Encoders (4 cohorts) \\
\midrule
CIFAR-10 (10) & Dir($\alpha$) & Tiny-ImageNet & Partial OOD & DINOv2-S, RN50, ConvNeXt-T, MNv3 \\
CIFAR-10 (10) & Dir(0.1) & STL-10 & Near-ID & DINOv2-S/B, DINO-RN50, ViT-MAE \\
CIFAR-100 (100) & Dir($\alpha$) & STL-10 & Partial OOD & DINOv2-S/B, DINO-RN50, ViT-MAE \\
EMNIST-Bal. (47) & Dir(0.1) & KMNIST & Distant OOD & DINOv2-S/B, DINO-RN50, ViT-MAE \\
Speech Cmds (10) & Speakers & 25 disj.\ words & Zero overlap & Wav2Vec2, HuBERT, WavLM, Data2Vec \\
\bottomrule
\end{tabular}}
\end{table}

\textbf{Baselines.}
We compare against seven baselines. \textbf{Conf+Cap} uses the same $(s, k_{\max})$ as \sys{} but ranks proxies by confidence $q_{i,m}$ alone; \textbf{Conf (no cap)} drops the per-class cap. \textbf{FedAUX+Cap} adapts certainty-weighted soft distillation~\cite{hoech2022fedauxfdp} to client-level DP with $\ell_2$-clipped updates ($\Delta_2 = 2$), Gaussian noise, and the same $(s, k_{\max})$. \textbf{DenseVote} sets $s=M$ as a Skellam adaptation of AE-DPFL~\cite{zhu2020aedpfl}. \textbf{Random+Cap} selects proxies uniformly at random under the same $(s, k_{\max})$. \textbf{DP-Proto(250)} runs Gaussian DP prototype aggregation on the single 250-client cohort sharing the student backbone. \textbf{DP-Proto Ens4} trains one DP prototype classifier per encoder cohort; because cohort membership is fixed and data-independent, each cohort receives the full $(\eps,\delta)$ by parallel composition~\cite[Theorem~4]{mcsherry2009privacy}. The server averages the four softmax outputs on $\mathcal{P}$ and distills the result into the student. We also report the four-backbone ensemble's direct-inference accuracy as a non-distilled reference.

\subsection{Main Heterogeneous Vision Results}
\begin{table*}[!t]
\centering
\caption{Locked-rule test accuracy (\%, mean $\pm$ SD across 10 independent Dirichlet partitions $\times$ 10 noise draws) on CIFAR-10 with four heterogeneous client backbones and unlabeled Tiny-ImageNet proxy ($N=1{,}000$, $\alpha=0.1$, $\delta=10^{-6}$). Bold marks the best single-student private method. Direct ensemble (*) runs all four backbones at inference time (not a single-student deployment).}
\label{tab:main_r3}
\begin{tabular}{@{}rrccccccc@{}}
\toprule
$M$ & $\varepsilon$ & FedQuota & Conf+Cap & FedAUX+Cap & DenseVote & DP-Proto(250) & DP-Proto Ens4 & Ens4 (direct*) \\
\midrule
1024 & 0.5 & \textbf{30.4 $\pm$ 1.6} & 26.4 $\pm$ 1.3 & 24.9 $\pm$ 0.5 & 17.7 $\pm$ 1.4 & 17.0 $\pm$ 1.0 & 19.9 $\pm$ 1.2 & 21.4 $\pm$ 0.8 \\
1024 & 1.0 & \textbf{55.8 $\pm$ 1.7} & 50.3 $\pm$ 1.7 & 43.7 $\pm$ 1.9 & 27.6 $\pm$ 1.5 & 26.8 $\pm$ 1.6 & 33.0 $\pm$ 1.3 & 36.2 $\pm$ 0.9 \\
1024 & 2.0 & \textbf{76.3 $\pm$ 1.6} & 74.6 $\pm$ 1.2 & 69.8 $\pm$ 2.2 & 48.2 $\pm$ 1.8 & 47.7 $\pm$ 1.4 & 55.5 $\pm$ 1.2 & 60.7 $\pm$ 1.4 \\
1024 & 4.0 & 84.7 $\pm$ 1.0 & \textbf{85.4 $\pm$ 0.8} & 80.6 $\pm$ 1.9 & 72.1 $\pm$ 2.0 & 73.9 $\pm$ 1.3 & 76.6 $\pm$ 1.8 & 80.5 $\pm$ 1.0 \\
1024 & 8.0 & 87.1 $\pm$ 0.9 & 88.6 $\pm$ 0.9 & 83.9 $\pm$ 1.6 & 84.1 $\pm$ 2.5 & \textbf{88.7 $\pm$ 0.7} & 86.9 $\pm$ 1.2 & 89.0 $\pm$ 1.3 \\
\midrule
2048 & 0.5 & \textbf{31.1 $\pm$ 1.4} & 27.2 $\pm$ 1.2 & 24.5 $\pm$ 1.6 & 17.5 $\pm$ 1.1 & 17.0 $\pm$ 1.0 & 20.9 $\pm$ 1.0 & 21.4 $\pm$ 0.8 \\
2048 & 1.0 & \textbf{54.3 $\pm$ 1.3} & 48.9 $\pm$ 1.4 & 44.6 $\pm$ 1.6 & 26.4 $\pm$ 0.9 & 26.8 $\pm$ 1.6 & 35.1 $\pm$ 1.1 & 36.2 $\pm$ 0.9 \\
2048 & 2.0 & \textbf{76.6 $\pm$ 1.1} & 75.1 $\pm$ 1.2 & 69.3 $\pm$ 1.2 & 48.2 $\pm$ 1.6 & 47.7 $\pm$ 1.4 & 58.7 $\pm$ 1.5 & 60.7 $\pm$ 1.4 \\
2048 & 4.0 & 85.7 $\pm$ 1.4 & \textbf{86.4 $\pm$ 1.3} & 81.5 $\pm$ 1.2 & 74.0 $\pm$ 2.5 & 73.9 $\pm$ 1.3 & 78.7 $\pm$ 1.6 & 80.5 $\pm$ 1.0 \\
2048 & 8.0 & 88.7 $\pm$ 1.0 & \textbf{89.9 $\pm$ 0.8} & 86.4 $\pm$ 1.3 & 85.9 $\pm$ 2.2 & 88.7 $\pm$ 0.7 & 88.2 $\pm$ 1.3 & 89.0 $\pm$ 1.3 \\
\bottomrule
\end{tabular}
\end{table*}

\begin{figure*}[!t]
\centering
\includegraphics[width=\textwidth]{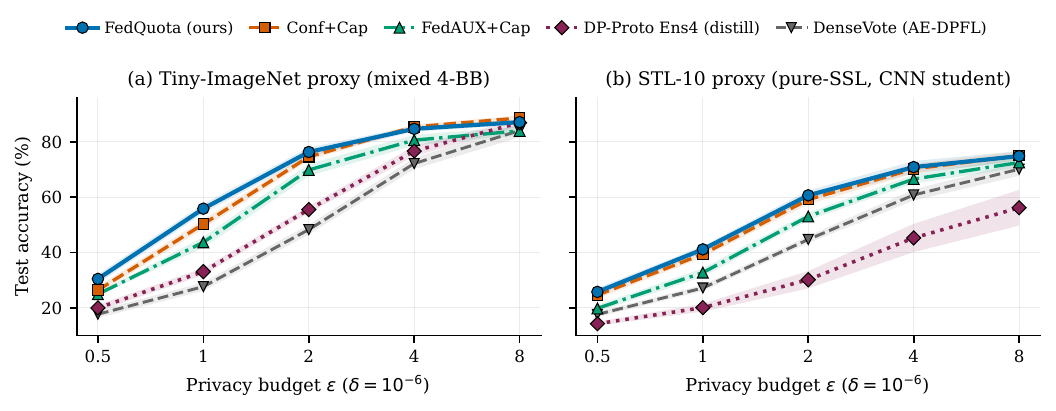}
\caption{Privacy--utility curves ($M=1{,}024$, $N=1{,}000$, $\alpha=0.1$, 10 independent partitions $\times$ 10 noise draws; shaded bands show $\pm 1$ SD across partitions) under the locked public rule. \sys{} outperforms all matched single-student baselines for $\eps \le 2$ on both (a) heavy-OOD Tiny-ImageNet and (b) pure-SSL STL-10.}
\label{fig:main}
\end{figure*}

On CIFAR-10~\cite{krizhevsky2009cifar} with four mixed backbones and the heavy-OOD Tiny-ImageNet~\cite{le2015tiny} proxy ($M=1{,}024$, 10 fresh partitions $\times$ 10 draws), \sys{} outperforms every single-student baseline across $\eps \in \{0.5, 1.0, 2.0\}$ on 10/10 partitions (Table~\ref{tab:main_r3}, Fig.~\ref{fig:main}(a)). Gains over DP-Proto Ens4 (distill) are $+10.51$\,pp at $\eps=0.5$ (30.4\% vs.\ 19.9\%, 95\% CI $[+9.09, +11.93]$), $+22.78$\,pp at $\eps=1.0$ (55.8\% vs.\ 33.0\%, $[+21.20, +24.35]$), and $+20.80$\,pp at $\eps=2.0$ (76.3\% vs.\ 55.5\%, $[+19.85, +21.76]$). At $\eps=1.0$, \sys{} also beats Conf+Cap by $+5.56$\,pp ($[+4.96, +6.16]$), FedAUX+Cap by $+12.17$\,pp ($[+10.74, +13.60]$), DenseVote by $+28.2$\,pp, and Random+Cap by $+40.8$\,pp (55.8\% vs.\ 15.0\%). The single \sys{} student also beats the four-backbone direct-inference ensemble (36.2\%) by $+19.6$\,pp. For $M=2{,}048$, the margins over Conf+Cap are $+3.99$\,pp at $\eps=0.5$, $+5.34$\,pp at $\eps=1.0$, and $+1.50$\,pp at $\eps=2.0$ (10/10 partitions each). Realized abstention rises from 3\% under \texttt{cap50} ($\eps \le 1$) to 19--22\% under \texttt{cap25} ($\eps > 1$).

At looser privacy ($\eps \ge 4.0$), \sys{} still leads FedAUX+Cap by $+2.29$ to $+4.21$\,pp and DP-Proto Ens4 (distill) by $+7.00$ to $+8.05$\,pp at $\eps=4.0$, while Conf+Cap edges ahead of \sys{} by $0.67$--$1.49$\,pp. The crossover is consistent with Theorem~\ref{thm:snr}: once $\mu$ drops, proxy diversity matters more than further concentration of votes on the nearest proxies.

\textbf{Matched-supervision pure-SSL control.}
Using four purely self-supervised encoders---DINOv2-S/14, DINOv2-B/14~\cite{oquab2024dinov2}, DINO ResNet-50~\cite{caron2021dino}, and ViT-MAE-Base~\cite{he2022mae}---with the independent STL-10~\cite{coates2011stl10} proxy (zero ImageNet labels, 10 partitions $\times$ 10 draws), the DINO ResNet-50 CNN student reaches 60.6\% at $\eps=2.0$ versus 30.1\% for DP-Proto Ens4 (distill) ($+30.53$\,pp) and 59.1\% for Conf+Cap ($+1.56$\,pp), while beating four-backbone direct inference (57.3\%) (Fig.~\ref{fig:main}(b)). With the DINOv2-S ViT student, \sys{} reaches 75.7\% at $\eps=2.0$ ($+26.11$\,pp vs.\ DP-Proto Ens4, $+10.9$\,pp vs.\ FedAUX+Cap, $+25.8$\,pp vs.\ DenseVote) and matches Conf+Cap within $0.25$--$0.48$\,pp. The STL-10 unlabeled split contains categories beyond its ten labeled classes~\cite{coates2011stl10}, yet remains much closer to CIFAR-10's natural-object distribution than Tiny-ImageNet's 200-class pool; in this setting, per-class capping accounts for most of the gain over uncapped confidence, whereas on Tiny-ImageNet (with mixed CNN/ViT encoders) local proximity provides an additional $+4$ to $+6$\,pp margin.

\subsection{Nonlinear Local Teachers and Cross-Modal Speech}
\begin{table*}[!t]
\centering
\caption{Cross-modal and nonlinear-head evaluation (\%, mean $\pm$ SD across 5 partitions $\times$ 10 draws, $N=1{,}000$, $M=1{,}024$, $\delta=10^{-6}$): (top) CIFAR-10 with 2-layer MLP local teachers on Tiny-ImageNet proxy; (bottom) Speech Commands v0.02 (1{,}000 natural speakers, 10 core keywords, disjoint-speaker and disjoint-word 25-word audio proxy, four pure-SSL audio encoders, WavLM student). Bold marks the highest accuracy per row.}
\label{tab:block5}
\begin{tabular}{@{}lrccccccc@{}}
\toprule
Setting & $\varepsilon$ & FedQuota & Conf+Cap & FedAUX+Cap & DenseVote & DP-Proto Ens4 & $\Delta$ vs.\ Conf+Cap & $\Delta$ vs.\ Ens4 \\
\midrule
CIFAR-10 (MLP) & 0.5 & \textbf{29.8 $\pm$ 1.0} & 25.7 $\pm$ 1.3 & 24.6 $\pm$ 1.7 & 19.3 $\pm$ 1.3 & 20.4 $\pm$ 2.3 & +4.07 & +9.41 \\
CIFAR-10 (MLP) & 1.0 & \textbf{52.3 $\pm$ 1.9} & 47.0 $\pm$ 1.2 & 42.3 $\pm$ 1.3 & 32.2 $\pm$ 1.2 & 33.3 $\pm$ 1.9 & +5.32 & +18.99 \\
CIFAR-10 (MLP) & 2.0 & \textbf{74.5 $\pm$ 2.1} & 73.3 $\pm$ 1.6 & 68.7 $\pm$ 1.4 & 54.8 $\pm$ 1.0 & 56.1 $\pm$ 2.7 & +1.22 & +18.48 \\
CIFAR-10 (MLP) & 4.0 & 83.5 $\pm$ 1.1 & \textbf{84.7 $\pm$ 0.3} & 79.6 $\pm$ 1.4 & 76.7 $\pm$ 1.6 & 75.9 $\pm$ 3.9 & -1.24 & +7.58 \\
CIFAR-10 (MLP) & 8.0 & 86.0 $\pm$ 0.9 & \textbf{88.5 $\pm$ 0.7} & 83.7 $\pm$ 1.0 & 85.9 $\pm$ 1.3 & 86.7 $\pm$ 1.6 & -2.42 & -0.68 \\
\midrule
Speech Commands & 0.5 & 16.3 $\pm$ 0.8 & 16.1 $\pm$ 0.6 & 14.7 $\pm$ 1.2 & \textbf{17.1 $\pm$ 1.1} & 11.9 $\pm$ 1.0 & +0.22 & +4.43 \\
Speech Commands & 1.0 & 26.5 $\pm$ 3.2 & 26.7 $\pm$ 2.9 & 20.5 $\pm$ 1.0 & \textbf{27.3 $\pm$ 2.4} & 13.7 $\pm$ 0.6 & -0.22 & +12.81 \\
Speech Commands & 2.0 & 51.0 $\pm$ 2.7 & \textbf{52.6 $\pm$ 3.6} & 39.9 $\pm$ 2.8 & 43.4 $\pm$ 2.7 & 17.4 $\pm$ 0.4 & -1.59 & +33.56 \\
Speech Commands & 4.0 & 65.6 $\pm$ 2.9 & \textbf{67.6 $\pm$ 3.2} & 56.0 $\pm$ 2.2 & 56.9 $\pm$ 2.0 & 24.6 $\pm$ 2.0 & -2.01 & +40.95 \\
Speech Commands & 8.0 & 72.3 $\pm$ 3.4 & \textbf{74.6 $\pm$ 2.9} & 65.4 $\pm$ 2.8 & 62.0 $\pm$ 2.4 & 39.0 $\pm$ 1.8 & -2.31 & +33.32 \\
\bottomrule
\end{tabular}
\end{table*}

\begin{figure*}[!t]
\centering
\includegraphics[width=\textwidth]{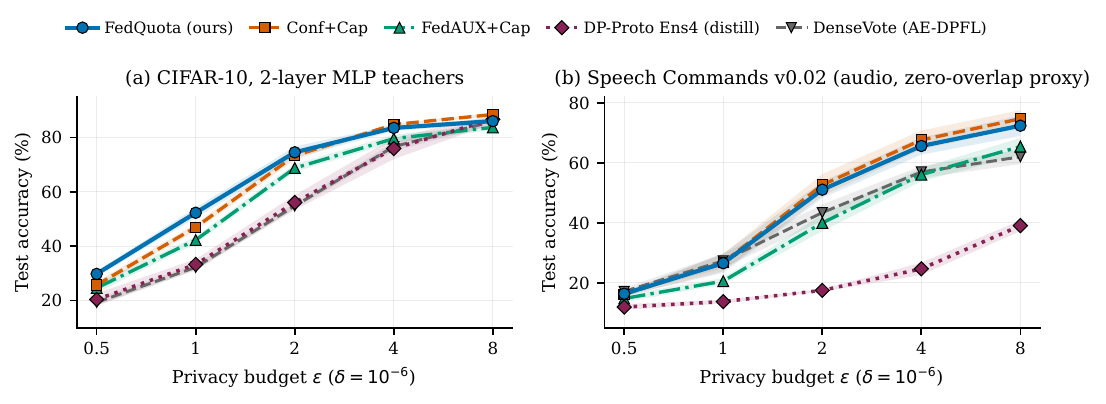}
\caption{Generalization to (a) 2-layer MLP local teachers on CIFAR-10 + Tiny-ImageNet and (b) Speech Commands v0.02 (1{,}000 natural speakers, 10 core keywords, disjoint-speaker and disjoint-word 25-word proxy, four pure-SSL audio encoders, WavLM student; 5 partitions $\times$ 10 draws).}
\label{fig:modalities}
\end{figure*}

\textbf{Two-layer MLP local teachers.}
Replacing linear client heads with 2-layer GELU MLPs (hidden width 128) on CIFAR-10 gives the same result at small $\eps$ (Table~\ref{tab:block5}, Fig.~\ref{fig:modalities}(a)). At $\eps=1.0$, \sys{} reaches 52.3\%, beating Conf+Cap by $+5.32$\,pp, FedAUX+Cap by $+10.0$\,pp, DenseVote by $+20.1$\,pp, and DP-Proto Ens4 by $+18.99$\,pp. It also leads Conf+Cap by $+4.07$\,pp at $\eps=0.5$ and $+1.22$\,pp at $\eps=2.0$, so the gain does not require linear heads.

\textbf{Speech Commands v0.02 (natural speakers).}
To test a second modality without synthetic partitioning, we evaluate Speech Commands v0.02~\cite{warden2018speech} on the 10 core keywords across $N=1{,}000$ speakers, using the other 25 words, spoken by held-out validation speakers, as the unlabeled audio proxy ($M=1{,}024$, $R=3$ noise/shift views). The four client cohorts use distinct pure-SSL audio encoders: Wav2Vec2-Base~\cite{baevski2020wav2vec}, HuBERT-Base~\cite{hsu2021hubert}, WavLM-Base~\cite{chen2022wavlm}, and Data2Vec-Audio-Base~\cite{baevski2022data2vec}, with a WavLM student (Table~\ref{tab:block5}, Fig.~\ref{fig:modalities}(b)). \sys{} beats DP-Proto Ens4 by $+12.81$\,pp at $\eps=1.0$ (26.5\% vs.\ 13.7\%), $+33.56$\,pp at $\eps=2.0$ (51.0\% vs.\ 17.4\%), $+40.95$\,pp at $\eps=4.0$ (65.6\% vs.\ 24.6\%), and $+33.32$\,pp at $\eps=8.0$ (72.3\% vs.\ 39.0\%), while beating FedAUX+Cap by $+6.9$ to $+11.1$\,pp and DenseVote by $+7.6$ to $+10.3$\,pp for $\eps \ge 2$ ($+6.0$\,pp over FedAUX+Cap at $\eps=1.0$).

Relative to Conf+Cap, \sys{} matches at $\eps \le 1.0$ ($\pm 0.22$\,pp) and trails by $1.59$--$2.31$\,pp at $\eps \ge 2.0$. The 25-word proxy contains no target-word utterances. We suspect that cosine proximity in these audio embeddings tracks speaker or channel similarity rather than lexical content, while confidence-only voting selects phonetically informative clips. In all evaluated settings, budgeted class-capped voting beats DP-Proto Ens4. When proxy overlap is expected to be near zero, proximity weighting can be turned off.

\subsection{Scaling, Collusion, and Student Rotation}
\begin{figure*}[!t]
\centering
\includegraphics[width=\textwidth]{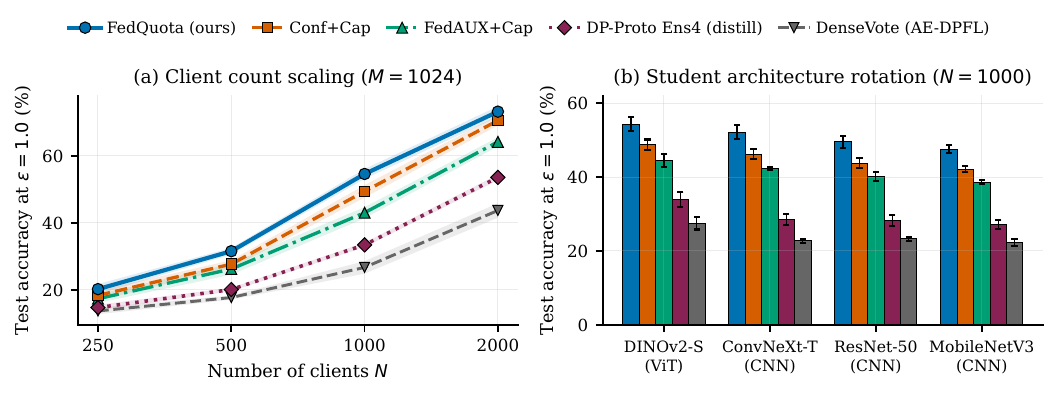}
\caption{(a) Client-count scaling at $\eps=1.0$ ($M=1{,}024$, $\alpha=0.1$, 5 partitions $\times$ 10 draws). (b) Rotating the single deployed student across all four incompatible architectures at $\eps=1.0$ ($N=1{,}000$). \sys{} leads by $+5.34$ to $+5.89$\,pp over Conf+Cap across every student architecture.}
\label{fig:scaling}
\end{figure*}

\begin{table}[!t]
\centering
\caption{Test accuracy (\%) under colluding or dropped client fraction $\gamma$ (honest count $N_h = \lceil (1-\gamma)N \rceil$, CIFAR-10 + Tiny-ImageNet, $M=1{,}024$, $N=1{,}000$, 5 partitions $\times$ 10 draws; seeds differ from the 10-partition sweep in Table~\ref{tab:main_r3}).}
\label{tab:collusion}
\resizebox{\linewidth}{!}{%
\begin{tabular}{@{}rrcccc@{}}
\toprule
$\gamma$ & $\varepsilon$ & FedQuota & Conf+Cap & FedAUX+Cap & DP-Proto Ens4 \\
\midrule
0.0 & 1.0 & 53.3 $\pm$ 1.8 & 47.9 & 43.4 & 31.5 \\
0.0 & 2.0 & 74.3 $\pm$ 1.1 & 72.8 & 68.7 & 54.9 \\
0.0 & 4.0 & 83.9 $\pm$ 0.6 & 84.5 & 80.5 & 73.7 \\
0.1 & 1.0 & 51.4 $\pm$ 2.2 & 46.2 & 41.6 & 30.2 \\
0.1 & 2.0 & 72.8 $\pm$ 2.3 & 70.9 & 67.2 & 53.1 \\
0.1 & 4.0 & 83.2 $\pm$ 0.5 & 83.6 & 79.9 & 72.4 \\
0.2 & 1.0 & 49.0 $\pm$ 2.3 & 43.4 & 39.6 & 28.8 \\
0.2 & 2.0 & 71.1 $\pm$ 1.6 & 69.3 & 65.4 & 51.2 \\
0.2 & 4.0 & 82.9 $\pm$ 0.9 & 83.3 & 79.2 & 70.9 \\
\bottomrule
\end{tabular}}
\end{table}

\textbf{Client scaling and skew.}
At $N=250$ (the tightest client-DP regime), \sys{} outperforms Conf+Cap at every $\eps \in \{0.5, 1, 2, 4, 8\}$ (up to $+3.93$\,pp at $\eps=4.0$, 57.7\% vs.\ 53.8\%) and beats DP-Proto Ens4 by $+23.88$\,pp at $\eps=4.0$ and $+24.15$\,pp at $\eps=8.0$ (Fig.~\ref{fig:scaling}(a)). At $N=2{,}000$ and $\eps=0.5$, \sys{} reaches 50.9\% versus 44.9\% for Conf+Cap ($+6.02$\,pp) and 31.8\% for DP-Proto Ens4 ($+19.09$\,pp). Under milder skew ($\alpha=0.5$, $N=1{,}000$), \sys{} reaches 41.3\% at $\eps=0.5$ ($+4.28$\,pp vs.\ Conf+Cap, $+22.20$\,pp vs.\ DP-Proto Ens4) and 63.0\% at $\eps=1.0$ ($+30.13$\,pp vs.\ DP-Proto Ens4).

\textbf{Student architecture rotation.}
Replacing the DINOv2-S student with ConvNeXt-Tiny, ResNet-50, or MobileNetV3-Large preserves the full advantage at $\eps=1.0$ (Fig.~\ref{fig:scaling}(b)): \sys{} wins by $+5.89$\,pp (ConvNeXt-Tiny, 52.1\%), $+5.73$\,pp (ResNet-50, 49.6\%), $+5.53$\,pp (DINOv2-S, 54.3\%), and $+5.34$\,pp (MobileNetV3-Large, 47.5\%) over Conf+Cap, and by $+20.35$ to $+23.54$\,pp over DP-Proto Ens4.

\textbf{Collusion and dropout.}
Table~\ref{tab:collusion} reports accuracy when a fraction $\gamma \in \{0.0, 0.1, 0.2\}$ of clients collude or drop out, inflating total Skellam variance by $1/(1-\gamma)$. At $\eps=1.0$, accuracy drops smoothly from 53.3\% ($\gamma=0$) to 49.0\% ($\gamma=0.2$) while keeping a $+5.51$\,pp margin over Conf+Cap and $+20.10$\,pp over DP-Proto Ens4.

\textbf{Homogeneous shared-backbone boundary.}
When all $1{,}000$ clients share the identical frozen DINOv2-S encoder ($M=1{,}024$), single-space DP-Proto achieves 49.0\%, 76.0\%, and 94.1\% at $\eps=0.5, 1.0, 4.0$, ahead of \sys{} at 43.2\%, 71.3\%, and 92.6\%. Single-space prototype averaging is preferable when every client runs the same encoder; \sys{} targets the heterogeneous regime where shared-space averaging cannot combine cohorts.

\subsection{Higher-Class External Replication}
\begin{figure*}[!t]
\centering
\includegraphics[width=\textwidth]{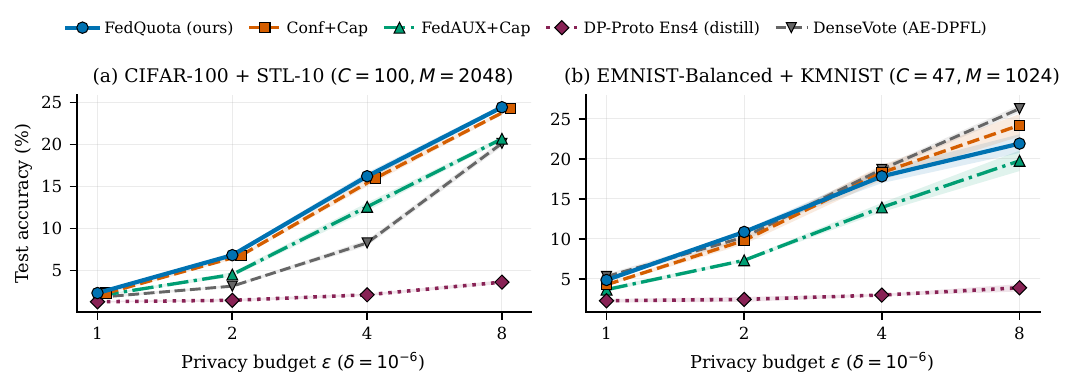}
\caption{External replication with four pure-SSL encoders using the unmodified $C=10$ locked rule (5 partitions $\times$ 10 draws). In (a), Conf+Cap markers are slightly offset horizontally so overlapping points remain visible. DP-Proto Ens4 collapses near random guessing, while \sys{} remains viable.}
\label{fig:external}
\end{figure*}

Under the unmodified $C=10$ rule, DP-Proto Ens4 fails on CIFAR-100~\cite{krizhevsky2009cifar} ($C=100$, STL-10 proxy, $M=2{,}048$) and EMNIST-Balanced~\cite{cohen2017emnist} ($C=47$, KMNIST~\cite{clanuwat2018deep} proxy, $M=1{,}024$) (Fig.~\ref{fig:external}). Clipping $C \times d$ stacked prototypes to unit $\ell_2$ norm collapses DP-Proto Ens4 to 1.3--3.6\% on CIFAR-100 and 2.3--3.9\% on EMNIST-Balanced (near 1.0\% and 2.1\% chance). On CIFAR-100 ($\alpha=0.1$), \sys{} reaches 16.2\% at $\eps=4.0$ ($+14.11$\,pp vs.\ DP-Proto Ens4, $+7.9$\,pp vs.\ DenseVote, $+3.6$\,pp vs.\ FedAUX+Cap) and 24.4\% at $\eps=8.0$, tying Conf+Cap within $0.2$\,pp. On EMNIST-Balanced, \sys{} leads at $\eps=2.0$ (10.9\%, $+1.06$\,pp vs.\ Conf+Cap, $+8.43$\,pp vs.\ DP-Proto Ens4), while DenseVote overtakes at $\eps=4.0$ (18.7\% vs.\ 17.8\%) and $\eps=8.0$ (26.3\% vs.\ 21.9\%).

Scaling the vote budget with class count via a public rule ($s = \min(M/2, \max(64, 2C))$ for $\eps \le 1$, $s = \min(M/2, \max(128, 4C))$ for $\eps > 1$, $k_{\max} = \lfloor s / \min(C, 8) \rfloor$) lifts $\eps=8.0$ accuracy to 25.6\% on CIFAR-100 ($+21.96$\,pp vs.\ DP-Proto Ens4, $+6.1$\,pp vs.\ DenseVote, $+0.32$\,pp vs.\ Conf+Cap) and 23.4\% on EMNIST-Balanced ($+19.42$\,pp vs.\ DP-Proto Ens4), while DenseVote remains ahead at 27.0\% on the distant KMNIST character proxy.

\subsection{Privacy Audit and Communication Overhead}
\begin{figure*}[!t]
\centering
\includegraphics[width=\textwidth]{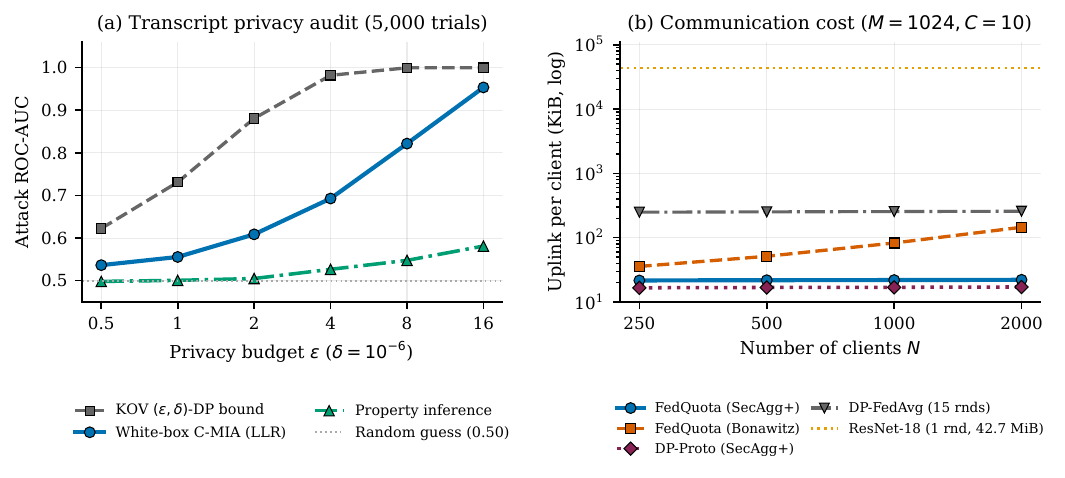}
\caption{(a) White-box Skellam log-likelihood-ratio client membership inference (C-MIA) and dominant-class property inference on $H_{\mathrm{noisy}}$ versus the theoretical KOV $(\eps,\delta)$-DP bound ($s=64$, $M=1{,}024$, $N=1{,}000$, 5{,}000 trials). (b) Per-client uplink bytes ($M=1{,}024$, $C=10$) comparing SecAgg+ and Bonawitz SecAgg against linear DP-FedAvg and one round of ResNet-18.}
\label{fig:attacks}
\end{figure*}

\begin{table}[!t]
\centering
\caption{Empirical privacy audit against the observable noisy histogram $H_{\mathrm{noisy}}$ ($s=64$, $M=1{,}024$, $N=1{,}000$, $\delta=10^{-6}$, 5{,}000 IN/OUT trials on a near-worst-case pair with $\|V_i - V_{i'}\|_1 = 126 \le 2s = 128$). All measured values remain below the theoretical Kairouz--Oh--Viswanath (KOV) bound (exact closed-form AUC).}
\label{tab:attacks}
\resizebox{\linewidth}{!}{%
\begin{tabular}{@{}rrrrrrr@{}}
\toprule
$\varepsilon$ & $\mu$ & C-MIA AUC & KOV AUC & TPR@1\% & KOV TPR@1\% & Prop.\ AUC \\
\midrule
0.5 & 14,403.4 & 0.5364 & 0.6225 & 0.0132 & 0.0165 & 0.4982 \\
1.0 & 3,664.8 & 0.5556 & 0.7311 & 0.0208 & 0.0272 & 0.5007 \\
2.0 & 948.7 & 0.6087 & 0.8808 & 0.0318 & 0.0739 & 0.5050 \\
4.0 & 254.0 & 0.6928 & 0.9820 & 0.0540 & 0.5460 & 0.5266 \\
8.0 & 71.9 & 0.8217 & 0.9997 & 0.1426 & 0.9997 & 0.5476 \\
16.0 & 22.8 & 0.9536 & 1.0000 & 0.4846 & 1.0000 & 0.5812 \\
\bottomrule
\end{tabular}}
\end{table}

\begin{table}[!t]
\centering
\caption{Loss-based membership inference directly on the distilled student model (100 IN / 100 OUT shadow runs, one-client removal, $s=64$, $M=1{,}024$, $N=1{,}000$, $\delta=10^{-6}$). At $\varepsilon=\infty$, deterministic zero-initialized AdamW yields identical noiseless runs that separate this fixed pair. At $\varepsilon=1.0$, TPR@1\% (4/100) lies within one binomial standard error of the nominal 0.0272 KOV bound.}
\label{tab:student_mia}
\begin{tabular}{@{}rcc@{}}
\toprule
Privacy budget $\varepsilon$ & Student MIA AUC & Student TPR@1\%FPR \\
\midrule
1.0 & 0.5648 & 0.0400 \\
2.0 & 0.5346 & 0.0200 \\
4.0 & 0.5540 & 0.0200 \\
8.0 & 0.5171 & 0.0000 \\
16.0 & 0.5552 & 0.0200 \\
$\infty$ & 1.0000 & 1.0000 \\
\bottomrule
\end{tabular}
\end{table}

\textbf{Transcript-level auditing.}
We audit the observable noisy histogram $H_{\mathrm{noisy}}$ directly using a near-worst-case replace-one-client pair with $\|V_i - V_{i'}\|_1 = 126 \le 2s = 128$ ($s=64$, $M=1{,}024$, $N=1{,}000$, 5{,}000 IN and 5{,}000 OUT trials). A white-box Neyman--Pearson distinguisher computes the exact Skellam log-likelihood ratio across all differing coordinates; a property-inference adversary tests total class-vote excess to infer the target client's dominant class. Every empirical ROC-AUC and TPR at 1\% FPR lies below the KOV~\cite{kairouz2015composition} theoretical bound (Table~\ref{tab:attacks}, Fig.~\ref{fig:attacks}(a)). Property-inference AUC remains near chance ($0.498$--$0.505$) for $\eps \le 2.0$.

\textbf{Distilled-student membership inference.}
To confirm that post-processing preserves privacy against an adversary observing only the deployed student~\cite{carlini2022lira}, we train 100 IN and 100 OUT shadow distilled students with a single target client included or removed (equivalent to replacement with an all-zero client, which satisfies $\Delta_1 \le s \le 2s$) from the $N=1{,}000$ pool and score membership by negative mean cross-entropy loss on the target client's local dataset (Table~\ref{tab:student_mia}). Without DP ($\eps=\infty$), deterministic zero-initialized AdamW produces identical noiseless runs that separate this fixed pair (1.0000 AUC). Under every finite DP budget ($\eps \in \{1, 2, 4, 8, 16\}$), attack AUC drops to 0.517--0.565 and TPR at 1\% FPR stays at 0.00--0.04 (the 4/100 value at $\eps=1.0$ falls within one binomial standard error of the nominal 0.0272 KOV bound).

\textbf{Communication overhead.}
For $N=1{,}000$, $M=1{,}024$, and $C=10$ using 16-bit integer shares, the raw \sys{} payload is 20.0\,KiB per client. Including cryptographic overhead, per-client uplink is 21.9\,KiB under SecAgg+~\cite{bell2020secure} and 82.6\,KiB under dense Bonawitz SecAgg~\cite{bonawitz2017practical}, compared with 254.6\,KiB for 15 rounds of linear-head DP-FedAvg and 42.7\,MiB for a single uncompressed ResNet-18 round (Fig.~\ref{fig:attacks}(b)). Across $N \in \{250, 500, 1{,}000, 2{,}000\}$, SecAgg+ uplink grows only from 21.6\,KiB to 22.1\,KiB.

\section{Limitations}
\sys{} assumes honest-but-curious clients that respect the vote budget $s$ and per-class cap $k_{\max}$; defending against malicious clients that inject more than $s$ ones requires zero-knowledge range and $\ell_1$-norm proofs inside secure aggregation. The protocol requires a fixed unlabeled public proxy pool $\mathcal{P}$. Our cross-proxy comparisons (Tiny-ImageNet, STL-10, KMNIST, and disjoint Speech Commands words) also vary in encoder family and modality, so they do not isolate proxy overlap from encoder calibration. When the proxy has zero semantic overlap with the target classes (disjoint words in Speech Commands) or is strongly distant at large $C$ (KMNIST for EMNIST), local feature proximity can track nuisance factors such as speaker identity, so confidence-only capped voting or larger class-scaled $s$ performs better. When all clients share an identical frozen encoder, single-space DP prototype aggregation achieves higher accuracy without a proxy pool. Our evaluations freeze pretrained backbones and train linear or two-layer MLP heads locally; end-to-end fine-tuning of full heterogeneous networks remains an open extension. Finally, secure aggregation is simulated numerically in software, with cryptographic bandwidth computed analytically from protocol formulas rather than measured over a wide-area network.

\section{Conclusion}
\sys{} provides single-round, client-level $(\eps,\delta)$-differentially private federated distillation across incompatible client architectures without labeled public data. A per-class-capped vote quota reduces sensitivity from $\sqrt{2M}$ to $\sqrt{2s}$, and fixed-length Skellam secure aggregation hides the chosen proxy indices. Under one public rule, the evaluation covers vision and speech, linear and MLP teachers, 250 to 2{,}000 clients, and up to 20\% collusion. In that range \sys{} beats four-cohort DP prototype ensembles by $+10.51$ to $+22.78$\,pp on CIFAR-10 ($M=1{,}024$, $\eps \le 2$) and by $+12.81$ to $+40.95$\,pp on Speech Commands ($\eps \in [1, 8]$). With MLP teachers at $\eps=8$ it trails by $0.68$\,pp. White-box audits stay below the KOV bound, and SecAgg+ uplink is 21.9\,KiB per client at $N=1{,}000$, $M=1{,}024$, $C=10$.

\section*{Use of Generative AI}
Google Gemini and OpenAI GPT were used during this work for coding assistance, experimental design feedback, technical review, and language editing. All experiments, proofs, figures, and manuscript text were reviewed and verified by the author, who takes full responsibility for the content of this paper.

\bibliographystyle{IEEEtran}
\bibliography{references}

\end{document}